\documentclass[11pt,a4paper]{neutralpreprint} 

\firstpage{1} 
\pubvolume{1}
\issuenum{1}
\articlenumber{0}
\pubyear{2026}
\copyrightyear{2026}

\datereceived{ } 
\daterevised{ } 
\dateaccepted{ } 
\datepublished{ } 

\Title{Dissipative Bose-Hubbard with atom pair losses and Quantum Trajectories}

\newcommand{\orcidauthorA}{0000-0003-3498-1102}
\newcommand{\orcidauthorB}{0000-0003-1545-8017}

\Author{Santiago F. Caballero-Benítez \textsuperscript{1}\orcidA{},
Alejandro Kunold \textsuperscript{2}\orcidB{}}

\AuthorNames{Santiago F. Caballero-Benítez, Alejandro Kunold}

\address{%
\textsuperscript{1} \quad
Departamento de Física Cuántica y Fotónica,
LSCSC-LANMAC, Instituto de Física,
Universidad Nacional Autónoma de México,
Ciudad de México 04510, México; scaballero@fisica.unam.mx
\\
\textsuperscript{2} \quad
\'Area de F\'isica Te\'orica y Materia Condensada,
Universidad Aut\'onoma Metropolitana,
Azcapotzalco, Av. San Pablo Xalpa 180,
CDMX, 02200, M\'exico; akb@azc.uam.mx
}
\corres{Correspondence: akb@azc.uam.mx}

\abstract{
Local two-body losses connect particle depletion to many-body correlations
in ultracold lattice gases. We investigate initially unit-filled
one-dimensional Bose--Hubbard lattices of $N_s$ sites with periodic
boundaries using direct Lindblad integration, quantum trajectories,
and a self-consistent single-site Gutzwiller mean-field description.
Direct and trajectory calculations show very good quantitative agreement
for occupations, number fluctuations, and condensate occupation per site
in small lattices. At a fixed observation time, increasing tunneling
produces greater depletion and number fluctuations. For each loss rate,
the occupation and fluctuation curves nearly coincide across seven to
thirteen sites. Subtracting the finite-size baseline $1/N_s$ from the
condensate occupation $f_c$ and dividing by $1-1/N_s$ produces a close
collapse of its curves across these sizes at each fixed loss rate.
Matrix-free propagation and particle-number sector reduction support
efficient calculations, with GPU benchmarks showing runtime reductions
of approximately $4$--$33$ and smaller active propagation working sets
for trajectories at the reported settings. Our findings point to regimes
with suppressed loss and occupation fluctuations, suggesting that control
of tunneling, interactions, and dissipation could help stabilize atomic
platforms for quantum computing and mitigate relevant noise. The
numerical strategies also offer prospects for more efficient simulations
of other correlated atomic systems.
}


\begin{document}

\section{Introduction}

Ultracold atoms in optical lattices provide a highly controllable platform
for investigating quantum many-body systems, owing to their tunable
lattice potentials, tunneling amplitudes, and interparticle interactions
\cite{greiner2002quantum,muller2012engineered,daley2014quantum,Lewenstein}.
Beyond their use as approximately isolated quantum systems, these platforms
also allow controlled coupling to the environment. Tailored dissipative
processes can therefore be used to prepare and stabilize many-body quantum
states \cite{diehl2008quantum,muller2012engineered}.

Experimentally, controlled dissipation has been implemented through
localized atom loss induced by electron beams
\cite{barontini2013controlling}, measurement backaction and decoherence
induced by photon scattering
\cite{patil2015measurement,luschen2017signatures}, on-site three-body loss
in gases with Feshbach-tuned interactions \cite{mark2012preparation}, and
inelastic two-body collisions in molecular gases \cite{syassen2008strong}.
In particular, photoassociation has enabled the experimental realization
of a dissipative Bose--Hubbard system with a tunable on-site two-body loss
rate \cite{tomita2017observation}.

The interplay between coherent tunneling, on-site interactions, and particle
loss gives rise to rich nonequilibrium dynamics in dissipative
Bose--Hubbard systems
\cite{garciaripoll2009dissipation,tomita2017observation}.
However, direct integration of the Lindblad equation becomes increasingly
demanding as the lattice size grows. For a fixed local occupation cutoff,
the many-body Hilbert-space dimension $D$ grows exponentially with the
number of sites, and the full density matrix contains $D^2$ elements.
Bosonic systems are particularly challenging because each site can
accommodate multiple particles, requiring an appropriate choice of local
occupation cutoff \cite{daley2014quantum}.

Direct numerical propagation of the Lindblad master equation can be
carried out in the density-matrix representation or its vectorized
Liouville-space form \cite{breuer321,havel2003}.
Storing the full density matrix during direct integration of the Lindblad
equation requires $\mathcal{O}(D^2)$ memory, where $D$
is the many-body Hilbert-space dimension. Quantum trajectory methods reduce
this state-storage requirement to $\mathcal{O}(D)$ per trajectory
by propagating stochastic wave functions
\cite{dalibard1992wavefunction,dum1992montecarlo,daley2014quantum}.
This reduction comes at the cost of averaging over many stochastic
realizations. In the infinite-ensemble limit, averaging the corresponding
pure-state density operators recovers the Lindblad dynamics; finite
ensembles introduce statistical uncertainty that must be assessed through
convergence checks.

The Gutzwiller single-site mean-field approximation provides a further
reduction in computational cost by factorizing the many-body density
operator into a product of local density operators
\cite{diehl2010dynamical,tomadin2011nonequilibrium}. This yields coupled
single-site master equations, which reduce to one self-consistent local
master equation for a homogeneous system. Because intersite correlations
are neglected, quantitative accuracy can be limited in strongly correlated
regimes, particularly in low spatial dimensions
\cite{tomita2017observation}.

In this work, we use quantum trajectories to investigate Bose-Hubbard
lattices with on-site two-body losses. We first benchmark the trajectory
implementation against direct integration of the Lindblad equation for a 7 site chain with an optimized algorithm to directly integrate the master equation efficiently. The trajectory and direct Lindblad calculations use the same Hamiltonian, loss operators,
initial state, occupation cutoff, and observation times. We compare averages over time of the 
number occupations, local number variances, and the condensate fraction,
using the direct Lindblad solution
as a reference for quantifying discrepancies and assessing the convergence
of finite-ensemble estimates as the number of trajectories increases.
We also compare these results with predictions from the Gutzwiller
single-site mean-field approximation to assess the effect of neglecting
intersite correlations on the same observables. We then apply the
trajectory method to larger lattices to characterize their dynamics across
different hopping and dissipation strengths. These larger-system
calculations require independent convergence checks with respect to the
number of trajectories, the accuracy of the time integration, and the
local occupation cutoff.

Our results show that quantum trajectories reproduce the direct
Lindblad predictions with very good quantitative agreement for the
mean occupation, number fluctuations, and condensate occupation per
site in the small-system benchmarks. At a fixed observation time,
increasing the hopping strength produces greater particle depletion
and larger number fluctuations. Remarkably, the occupation and
fluctuation curves nearly coincide for lattices containing seven to
thirteen sites at each fixed loss rate. The condensate occupation
$f_c$ exhibits a finite-size baseline $1/N_s$ at weak hopping.
Subtracting this baseline and rescaling by $1-1/N_s$ likewise produces
a close collapse of its curves across these lattice sizes, revealing
a simple empirical dependence on system size under the conditions
studied.

The GPU benchmarks also demonstrate substantially shorter runtimes
and smaller active propagation working sets for quantum trajectories
than for direct density-matrix propagation at the reported numerical
settings. These computational advantages support simulations of
larger lattices, with trajectory calculations extending up to thirteen
sites, with reasonable computational times. 

This work is organized as follows. Section~2 introduces the model,
initial conditions, observables, and analytical limits, and describes
the direct Lindblad, quantum-trajectory, and Gutzwiller mean-field
approaches together with their computational implementations.
Section~3 presents the numerical consistency checks and computational
benchmarks, followed by the results for particle depletion, number
fluctuations, and condensate occupation, including their dependence
on lattice size. Section~4 summarizes the main findings and outlines
directions for further investigation.

\section{Materials and Methods}

\subsection{Lindblad equation}

We consider ultracold bosonic atoms confined to a finite optical lattice
and subject to local two-body losses. Such losses can be induced by a
photoassociation (PA) laser that couples pairs of atoms at the same site
to a rapidly decaying molecular state. The coherent dynamics are
described by the Bose--Hubbard Hamiltonian
\begin{equation}
\mathcal{H} =  - J\sum_{\langle j,k\rangle}
      \left(\hat{b}_j^\dagger \hat{b}^{\phantom{\dagger}}_k+\hat{b}_k^\dagger \hat{b}^{\phantom{\dagger}}_j\right)+\frac{U}{2}\sum_{j=1}^{N_s} \hat n_j(\hat n_j-1)
    - \mu\sum_{j=1}^{N_s} \hat n_j,
\label{eq:bh-loss-hamiltonian}
\end{equation}
where $N_s$ is the number of sites, $b_j^\dagger$ and $b_j$ create and
annihilate a boson at site $j$, and $n_j=b_j^\dagger b_j$ is the local
number operator. The parameters $U$, $J$, and $\mu$ denote the interaction
energy, tunneling amplitude, and chemical potential, respectively. The sum $\langle j,k\rangle$ is over the nearest neighbors, and for simplicity we consider a 1D chain with periodic boundary conditions that approximates a slice in the center of the trapped system minimizing edge effects,  and neglecting trap deformations. 

Local pair losses are described by the operators $\hat A_j=\hat b_j^2$. The
effective atomic density matrix obeys the Lindblad Master equation
\citep{garciaripoll2009,breuer321}
\begin{equation}
\frac{d\hat\rho(t)}{dt}
= \mathcal{L}[\hat\rho(t)]
= -\frac{\mathrm{i}}{\hbar}[\mathcal{H},\hat\rho(t)]
  + \frac{\Gamma_{\textrm{PA}}}{4}\sum_{j=1}^{N_s}
    \left[
      2\hat A_j^{\phantom{\dagger}}\hat\rho(t)\hat A_j^{\dagger}
      -\left\{\hat A_j^{\dagger} \hat A_j{\phantom{\dagger}},\hat\rho(t)\right\}
    \right],
\label{eq:bh-loss-Master}
\end{equation}
where $\{X,Y\}=XY+YX$ and $\Gamma_{\textrm{PA}}\geq 0$ is the two-body loss
coefficient, with units of inverse time. Here,
$\hat A_j^{\dagger} \hat A_j=\hat n_j(\hat n_j-1)$. With this convention, the jump operators in the standard Lindblad form are $\sqrt{\Gamma_{\textrm{PA}}/2}\,\hat b_j^2$.

\subsection{Hilbert space of the problem and initial conditions}
Following the typical setup of the experimental realization in \cite{tomita2017observation},
we will consider unit filling, which can be routinely prepared in ultra-cold experiments
with optical lattices. Note that, due to finite tunneling amplitudes and the fact
that the system is dissipative, one needs to consider a variable occupation
local Hilbert space spanning different occupations that is parametrically
controlled by the chemical potential. The ground state on this basis without
dissipation is a coherent superposition of Fock states.
The computational basis is the tensor-product
Fock space
\begin{equation}
\mathcal{F}
= \operatorname{span}\left\{
  |n_1,\ldots,n_{N_s}\rangle
  \;:\;0\leq n_j\leq n_{\textrm{max}}
  \right\},
\qquad
\label{eq:bh-loss-fock}
\end{equation}

The normalized Fock states are
\begin{equation}
|n_1,\ldots,n_{N_s}\rangle
= \prod_{j=1}^{N_s}
  \frac{(\hat b_j^\dagger)^{n_j}}{\sqrt{n_j!}}
  |0,\ldots,0\rangle.
\end{equation}

As we are primarily interested, on the effect of interactions across the superfluid (SF) to Mott-insulator (MI) transition, the physics near the transition are governed by particle-hole fluctuations. Therefore, it is reasonable to consider occupation numbers $n_\textrm{max}\geq 1$, but below $n_{\textrm{max}}=N_s$ which would be the maximum allowed occupation in the local Hilbert space per site at unit filling. Note that the Hilbert space of the problem has a size $\dim(\mathcal{F})=(1+n_\textrm{max})^{N_s}$. Near the transition $n_\textrm{max}\sim 3-4$ for unit filling is reasonable for the closed system, and we find in our simulations this also works for atom pair losses. Thus, the truncation of $n_\textrm{max}<N_s$, allows to reduce the computational demands of an exact simulation with qualitative similar behavior. Therefore, the ground state  of the system  $|\psi_0\rangle$ depends via the Hamiltonian on  $J$, $U$,  by construction on  $n_\textrm{max}$ and $\mu$ fixes the filling so that $\langle \hat n_i\rangle=1$.The initial density matrix is $\hat\rho(0)=|\psi_0\rangle\langle\psi_0|$.

The initial state $|\psi_0\rangle$ has a definite total particle number $N_0$ (with $N_0 = N_s$ at unit filling). Because the Hamiltonian $\mathcal{H}$ commutes with the total number operator $\hat{N} = \sum_{j=1}^{N_s}\hat{n}_j$ ($\Delta N = 0$) and each two-body loss operator $\hat{A}_j = \hat{b}_j^2$ lowers the total particle number by exactly two ($\Delta N = -2$), the evolution generates no coherences between different $N$ sectors. Consequently, the density matrix remains block-diagonal in sectors of fixed $N$, with support restricted to
\begin{equation}
\hat\rho(t)=\bigoplus_{q=0}^{\lfloor N_0/2\rfloor}
\hat\rho_{N_0-2q}(t).
\label{sectors}
\end{equation}
Two-body losses couple each populated sector monotonically to the sector with two fewer particles, preserving particle-number parity: the reachable sectors are $N = \ldots, 7, 5, 3, 1$ (with $N \le N_0$) for odd $N_0$, and $N = \ldots, 6, 4, 2, 0$ (with $N \le N_0$) for even $N_0$. As tunneling combines with pair dissipation to drive population down this parity ladder, the ladder terminates at the lowest reachable sectors: $N = 0$ (the empty vacuum) for even $N_0$ and $N = 1$ (a single surviving boson across the lattice) for odd $N_0$. Because double occupancy cannot occur in either sector, two-body losses vanish identically there, making them protected configurations against further decay.

\subsection{The observables}
In this work, we are interested on how the many-body interactions affect the particle loss rate and the properties of the system dynamically across the SF-MI transition at finite time evolution. To this end, we analyze the system suing the typical observables that diagnose the behavior across the SF-MI transition\cite{Lewenstein}. The density matrices are used to evaluate the dynamical mean occupation
per site, quantum fluctuations and the condensate fraction,
\begin{equation}
n(t)=\frac{1}{N_s}\sum_{j=1}^{N_s}\langle \hat n_j\rangle_t,
\qquad
\Delta^2(t)=\left(\frac{1}{N_s}\sum_{j=1}^{N_s}
\langle \hat n_j^2\rangle_t\right)-n(t)^2,
\end{equation}
and 
\begin{equation}
f_c(t) = \frac{\lambda_{\textrm{max}}\left[ \rho^{(1)}(t)\right]}{N_s}
\end{equation}
with $\langle \mathcal{O}\rangle_t=\operatorname{Tr}[\hat\rho(t)\mathcal{O}]$
and
\begin{equation}
\rho^{(1)}_{i,j}(t) = \mathrm{Tr}\left[\hat b_i^{\dagger}\hat b_j{\phantom{\dagger}}\hat\rho(t)\right],
\end{equation}
is the one-body reduced density matrix\cite{Yang}, and $\lambda_{\mathrm{max}}\!\left[\rho^{(1)}(t)\right]$ is the maximum eigenvalue of the matrix ${\rho}^{(1)}(t)$. While it is interesting to look at the individual trajectories over time, an efficient characterization of the overall behavior in the system can be done using the average over time observables which are defined as $\bar n$, $\bar \Delta^2$, and $\bar f_c$, with,
\begin{eqnarray}
    \bar{\mathcal{O}}&=&\langle\langle \mathcal{O}\rangle\rangle_{t_\textrm{max}}=\frac{1}{t_\textrm{max}}\int_0^{t_{\textrm{max}}}\mathcal{O}(t)dt
    \\
    &\approx&\frac{1}{M+1}\sum_{m=0}^M\mathcal{O}(m\Delta t),
    \label{finavg}
\end{eqnarray}
with, $0<\Delta t\ll1$, and $M=[t_{\textrm{max}}/\Delta t]\in \mathbb{Z}^+$. 
This average over time is readily accessible from the experimental point of view, with directly measurable quantities $\bar n$ and $\bar \Delta^2$, and while more involved the coherences, i.e. the off-diagonal elements of $\rho^{(1)}$, can be accessed. A practical reasons to analyze this averages over time are two fold, it is a straight forward controllable procedure to benchmark by different approximation schemes in computations or experimentally efficient given a set of measurements at different times. Additionally, it is intuitive that this scheme reproduces for $\Gamma_{\mathrm{PA}}\to 0$, the expected behavior of the ground state solution. Therefore, with this measurement scheme, we can anticipate the behavior as $J/U$ or $\Gamma_{\mathrm{PA}}$ are varied, and identify key elements of the physical mechanism acting on the system. Note that  our physically motivated truncation of he basis has its maximum effect as we approach the perfect superflid limit ($J/U\gg 1$), and its consequence is an underestimation of the quantum fluctuations and the condensate fraction of the system to a few percent.   

\subsection{Analytical limits}
Straightforward algebra with properties of the trace and using the Master equation \ref{eq:bh-loss-Master}, allows us to have the equation,
\begin{eqnarray}
\frac{d n}{d t}&=&-\frac{\Gamma_{\textrm{PA}}}{N_s}\sum_j\langle\hat n_j(\hat n_j-1)\rangle_t
\\
&=&-\Gamma_{\textrm{PA}}(\Delta^2+n^2-n),
\label{eqn:mn}
\end{eqnarray}
with $n(0)=1$, $n\equiv n(t)$, and $\Delta^2\equiv\Delta^2(t)$. 
Considering $N_s\gg1$ using the above, with $J/U\ll1$, i.e. in a perfect MI (PMI), then $\Delta^2=0$. It follows that 
\begin{equation}
\left.\frac{d n}{d t}\right\vert_{\textrm{PMI}}=-\Gamma_{\textrm{PA}}(n^2-n).
\end{equation}
Therefore, $n(t)=1$ and $\bar n=1$. 
In contrast, for a perfect SF (PSF) with $\Delta^2=n$,
\begin{equation}
\left.\frac{d n}{d t}\right\vert_{\textrm{PSF}}=-\Gamma_{\textrm{PA}} n^2.
\end{equation}
Thus, without interactions, i.e. $J/U\gg 1$,
\begin{eqnarray}
n&=&\frac{1}{\Gamma_{\textrm{PA}}  t+1}, \quad\textrm{and}
\\
\bar n&=&\frac{\log(1+\Gamma_{\textrm{PA}}t_{\mathrm{max}})}{\Gamma_{\textrm{PA}}t_{\mathrm{max}}}.
\end{eqnarray}
This gives us a clear picture of what to expect for finite $J/U$. It is clear that the particle loss will be suppressed as starting from the MI state and as we move towards the SF, then particle losses will be maximal for $J/U\gg1$, while falling algebraically. Moreover for short time averages $\bar n\sim 1$ while for long time averages $\bar n\sim \log(\Gamma_{\textrm{PA}}t_{\mathrm{max}})/(\Gamma_{\textrm{PA}}t_{\mathrm{max}})$. Then, we can expect that for short times the region dominated by Mott physics to be larger, while as dissipation increases or the integration time is larger SF physics will be more visible, that is,  we will see an enhancement of the quantum fluctuations ($\Delta^2\neq0$) and the condensate fraction. However, quantum fluctuations will be capped by the maximum available density in the system. This is precisely what our simulations will corroborate, as the rate equation \ref{eqn:mn} is implicitly highly nonlinear via the implicit dependence on the full dynamical quantum many-body state. 

\subsection{Direct numerical solution of the Lindblad equation}

Let $D = \dim(\mathcal{F}) = (1 + n_{\mathrm{max}})^{N_s}$ denote the dimension of the truncated many-body Fock space~\eqref{eq:bh-loss-fock}. Labeling the Fock basis states by $|\alpha\rangle$ with $\alpha \in \{1, \ldots, D\}$, the matrix units $E_{\alpha\beta} = |\alpha\rangle\langle\beta|$ form an orthonormal operator basis under the Hilbert--Schmidt inner product, $\langle X, Y \rangle = \operatorname{Tr}(X^\dagger Y)$. In this basis,
\begin{equation}
\hat\rho(t) = \sum_{\alpha,\beta=1}^{D} \rho_{\alpha\beta}(t)\,E_{\alpha\beta},
\end{equation}
with scalar matrix elements $\rho_{\alpha\beta}(t) = \langle\alpha|\hat\rho(t)|\beta\rangle$. Stacking the columns of $\hat\rho(t)$ produces the vector $\boldsymbol{\rho}(t) = \operatorname{vec}[\hat\rho(t)]$, which has $D^2$ components, reflecting the $\mathcal{O}(D^2)$ state-storage requirement noted in the Introduction. Equation~\eqref{eq:bh-loss-Master} then becomes
\begin{equation}
\frac{d\boldsymbol{\rho}(t)}{dt}
= \mathsf{L}\boldsymbol{\rho}(t),
\end{equation}
with the $D^2 \times D^2$ matrix representation
\citep{Henderson01011981,havel2003,kunold2024vectorization}
\begin{equation}
\begin{aligned}
\mathsf{L} ={} & -\frac{\mathrm{i}}{\hbar}
\left(I_D \otimes \mathcal{H} - \mathcal{H}^\top \otimes I_D\right) \\
& + \frac{\Gamma_{\mathrm{PA}}}{4}\sum_{j=1}^{N_s}
\left[
2\hat{A}_j^* \otimes \hat{A}_j
- I_D \otimes \hat{Q}_j - \hat{Q}_j^\top \otimes I_D
\right],
\end{aligned}
\label{eq:bh-loss-vectorized}
\end{equation}
where $\hat{Q}_j = \hat{A}_j^\dagger \hat{A}_j$, $I_D$ is the $D \times D$ identity matrix, the operators $\mathcal{H}$, $\hat{A}_j$, and $\hat{Q}_j$ are understood as their $D \times D$ matrix representations in the basis $\{|\alpha\rangle\}$, and $*$ and $\top$ denote elementwise complex conjugation and transposition, respectively. Propagating the full system directly therefore involves a $D^2 \times D^2$ sparse superoperator acting on a $D^2$ component vector. However, because $\hat\rho^\dagger = \hat\rho$ (Hermiticity) and the evolution remains confined to the block-diagonal subspaces of Eq.~\eqref{sectors}, it suffices to compute only the upper triangular elements ($\alpha \le \beta$) within each populated fixed-$N$ block, reconstructing lower triangular entries via $\rho_{\beta\alpha} = \rho_{\alpha\beta}^*$, which we verified in our computations. On a uniform time grid with step $\Delta t$, the propagation step reads
\begin{equation}
\boldsymbol{\rho}_m = \exp(\mathsf{L}\Delta t)\,\boldsymbol{\rho}_{m-1},
\end{equation}
for $m \in \{1, \ldots, M\}$ with $M = \lfloor t_{\mathrm{max}}/\Delta t \rfloor$ and $\boldsymbol{\rho}_0 = \operatorname{vec}[\hat\rho(0)]$. Because $\mathsf{L}$ is time-independent, for a fixed $\Delta t$ the propagator can either be precomputed once or applied using a matrix-free algorithm, as done in this work to avoid assembling the superoperator explicitly. Reshaping the vector recovers the density matrix at each step, $\hat\rho(m\Delta t) = \mathrm{vec}^{-1}(\boldsymbol{\rho}_m)$.

\subsection{Stochastic Schr\"odinger equation and Quantum Trajectories}

Following the quantum-jump unraveling formalism of \cite{tian1992quantum,carmichael1993quantum,dalibard1992wavefunction,dum1992montecarlo,Wiseman_Milburn_2009,daley2014quantum}, the Lindblad master equation~\eqref{eq:bh-loss-Master} with $N_s$ independent local two-body loss channels $\hat{A}_j = \hat{b}_j^2$ ($j = 1, \ldots, N_s$) is exactly unraveled by the multi-channel stochastic Schr\"odinger equation (SSE)
\begin{multline}
\mathrm{d}|\psi_I(t)\rangle 
= \Biggl[ \sum_{j=1}^{N_s} \mathrm{d}N_j(t) \left( \frac{\hat{A}_j}{\sqrt{\langle\hat{A}_j^\dagger \hat{A}_j\rangle_I(t)}} - 1 \right)
\\
- \mathrm{d}t \left( \frac{\Gamma_{\mathrm{PA}}}{4} \sum_{j=1}^{N_s}\left[\hat{A}_j^\dagger \hat{A}_j - \langle \hat{A}_j^\dagger \hat{A}_j \rangle_I(t) \right] + \frac{\mathrm{i}}{\hbar}\mathcal{H} \right) \Biggr] |\psi_I(t)\rangle,
\label{eq:sse-local}
\end{multline}
where $\hat{A}_j^\dagger \hat{A}_j = \hat{n}_j(\hat{n}_j - 1)$ and $\langle \hat{\mathcal{O}} \rangle_I(t) = \langle\psi_I(t)|\hat{\mathcal{O}}|\psi_I(t)\rangle$. Here, $\{\mathrm{d}N_j(t)\}_{j=1}^{N_s}$ are independent Poisson increments taking values in $\{0, 1\}$, satisfying $\mathrm{d}N_j(t)\,\mathrm{d}N_k(t) = \delta_{jk}\,\mathrm{d}N_j(t)$ with conditional expectation values
\begin{equation}
\mathbb{E}[\mathrm{d}N_j(t)] = \frac{\Gamma_{\mathrm{PA}}}{2}\,\langle \hat{A}_j^\dagger \hat{A}_j \rangle_I(t)\,\mathrm{d}t = \frac{\Gamma_{\mathrm{PA}}}{2}\,\langle \hat{n}_j(\hat{n}_j - 1) \rangle_I(t)\,\mathrm{d}t.
\label{eq:poisson-rate}
\end{equation}
By It\^o calculus for point processes, taking the ensemble average $\mathbb{E}[|\psi_I(t)\rangle\langle\psi_I(t)|]$ over realizations of Eq.~\eqref{eq:sse-local} reproduces Eq.~\eqref{eq:bh-loss-Master} exactly without introducing any collective-dissipation approximation.

Between quantum jumps ($\mathrm{d}N_j = 0$ for all $j$), the unnormalized state evolves under the time-independent non-Hermitian effective Hamiltonian (in units of inverse time)
\begin{equation}
\mathcal{H}_{\mathrm{NH}} = \frac{\mathcal{H}}{\hbar} - \mathrm{i}\frac{\Gamma_{\mathrm{PA}}}{4}\sum_{j=1}^{N_s}\hat{A}_j^\dagger \hat{A}_j = \frac{\mathcal{H}}{\hbar} - \mathrm{i}\frac{\Gamma_{\mathrm{PA}}}{4}\sum_{j=1}^{N_s}\hat{n}_j(\hat{n}_j - 1),
\label{eq:H-nh}
\end{equation}
with non-Hermitian propagator
\begin{equation}
\hat{U}_{\mathrm{NH}}(\Delta t) = \exp\left(-\mathrm{i}\mathcal{H}_{\mathrm{NH}}\Delta t\right).
\label{NH-evo}
\end{equation}
Over a single time step $\Delta t$, acting with $\hat{U}_{\mathrm{NH}}(\Delta t)$ on a normalized state $|\psi_m\rangle$ yields the unnormalized trial state $|\tilde{\psi}_{m+1}\rangle = \hat{U}_{\mathrm{NH}}(\Delta t)|\psi_m\rangle$, whose norm decay equals the total jump probability across all $N_s$ sites up to $\mathcal{O}(\Delta t^2)$,
\begin{equation}
\delta p = 1 - \langle\tilde{\psi}_{m+1}|\tilde{\psi}_{m+1}\rangle = \sum_{j=1}^{N_s} \delta p_j + \mathcal{O}(\Delta t^2),
\qquad
\delta p_j = \frac{\Gamma_{\mathrm{PA}}}{2}\Delta t\, w_j,
\label{eq:jump-prob}
\end{equation}
where
\begin{equation}
w_j = \langle\psi_m|\hat{A}_j^\dagger \hat{A}_j|\psi_m\rangle = \langle\psi_m|\hat{n}_j(\hat{n}_j - 1)|\psi_m\rangle
\label{eq:site-weights}
\end{equation}
is the local pair-occupancy weight at site $j$. Because the photoassociation rate $\Gamma_{\mathrm{PA}}$ is uniform across the lattice, whenever a jump occurs, the conditional probability that the pair loss takes place at site $j$ is independent of $\Gamma_{\mathrm{PA}}$ and $\Delta t$,
\begin{equation}
P(j \mid \mathrm{jump}) = \frac{\delta p_j}{\sum_{l=1}^{N_s}\delta p_l} = \frac{w_j}{W},
\qquad
W = \sum_{l=1}^{N_s} w_l.
\label{eq:cond-jump-prob}
\end{equation}

On the uniform time grid $m \in \{0, 1, \ldots, M\}$ with $M = \lfloor t_{\mathrm{max}}/\Delta t \rfloor$, a single quantum trajectory is generated via the Monte Carlo wave-function (MCWF) protocol:
\begin{enumerate}
    \item Initialize $m = 0$ with the normalized state $|\psi_0\rangle$ in particle-number sector $N = N_0$ and record the observables at $m = 0$.
    \item If $N = 0$ (empty vacuum), all subsequent observables vanish and the trajectory terminates. Otherwise, propagate $|\psi_m\rangle$ over one step $\Delta t$ under the non-Hermitian propagator~\eqref{NH-evo} within the current particle-number sector $\mathcal{S}_N$,
    \begin{equation*}
    |\tilde{\psi}_{m+1}\rangle = \hat{U}_{\mathrm{NH}}(\Delta t)|\psi_m\rangle,
    \end{equation*}
    and compute its squared norm $\mathcal{N}_{m+1} = \langle\tilde{\psi}_{m+1}|\tilde{\psi}_{m+1}\rangle$ and total jump probability $\delta p = 1 - \mathcal{N}_{m+1}$.
    \item Draw a uniformly distributed random number $r_1 \in (0, 1]$.
    \item \emph{No-jump branch:} If $r_1 \ge \delta p$ (or if $N < 2$, for which no on-site pair exists and $\delta p = 0$), renormalize the non-Hermitian evolved state while remaining in sector $\mathcal{S}_N$:
    \begin{equation*}
    |\psi_{m+1}\rangle = \frac{|\tilde{\psi}_{m+1}\rangle}{\sqrt{\mathcal{N}_{m+1}}}.
    \end{equation*}
    \item \emph{Local jump branch:} If $r_1 < \delta p$ (and $N \ge 2$), evaluate the site-resolved pair weights $w_j = \langle\psi_m|\hat{n}_j(\hat{n}_j - 1)|\psi_m\rangle$ for $j = 1, \ldots, N_s$ and their sum $W = \sum_{j=1}^{N_s} w_j$. Draw a second uniform random number $r_2 \in (0, 1]$ and select a single jump site $j^*$ by inverse-transform sampling from Eq.~\eqref{eq:cond-jump-prob}, i.e., the smallest $j^* \in \{1, \ldots, N_s\}$ satisfying $\sum_{l=1}^{j^*} w_l \ge r_2 W$. Apply the local pair-annihilation operator $\hat{A}_{j^*} = \hat{b}_{j^*}^2$ (contracting the wave function from sector $\mathcal{S}_N$ into sector $\mathcal{S}_{N-2}$) and normalize:
    \begin{equation*}
    |\psi_{m+1}\rangle = \frac{\hat{A}_{j^*}|\psi_m\rangle}{\sqrt{w_{j^*}}},
    \end{equation*}
    where $\langle\psi_m|\hat{A}_{j^*}^\dagger \hat{A}_{j^*}|\psi_m\rangle = w_{j^*}$. Update $N \leftarrow N - 2$.
    \item Record the step-$(m+1)$ observables, increment $m \leftarrow m + 1$, and repeat from Step~2 until $m = M$.
\end{enumerate}

At each step $m$ of trajectory $k \in \{1, \ldots, N_T\}$, linear observables and the corresponding pure-state density operator are given by
\begin{equation}
\mathcal{O}_k(m\Delta t) = \langle\psi_m|\hat{\mathcal{O}}|\psi_m\rangle,
\qquad
\hat\rho_k(m\Delta t) = |\psi_m\rangle\langle\psi_m|.
\end{equation}
Averaging over $N_T$ independent trajectories yields the instantaneous ensemble estimates
\begin{align}
\mathcal{O}(m\Delta t) &\approx \langle\langle\mathcal{O}(m\Delta t)\rangle\rangle_{Qt} = \frac{1}{N_T}\sum_{k=1}^{N_T} \mathcal{O}_k(m\Delta t), \\
\hat\rho(m\Delta t) &\approx \langle\langle\hat\rho(m\Delta t)\rangle\rangle_{Qt} = \frac{1}{N_T}\sum_{k=1}^{N_T} \hat\rho_k(m\Delta t),
\end{align}
and, for time-averaged linear observables over the $M + 1$ grid points,
\begin{equation}
\bar{\mathcal{O}} \approx \langle\langle\bar{\mathcal{O}}\rangle\rangle_{Qt} = \frac{1}{(M+1)N_T}\sum_{m=0}^{M}\sum_{k=1}^{N_T} \mathcal{O}_k(m\Delta t),
\end{equation}
while nonlinear functionals of $\hat\rho(t)$, namely $\Delta^2(t)$ and $f_c(t)$, are evaluated from the ensemble-averaged moments and one-body reduced density matrix, as detailed below. Thus, the trajectory ensemble captures both measurement-induced single-trajectory behavior (as studied in many-body settings in \cite{Caballero0,Caballero1,Caballero2}) and exact ensemble-averaged Lindblad dynamics. As noted in the Introduction, quantum trajectories reduce state storage from $\mathcal{O}(D^2)$ to $\mathcal{O}(D)$ per trajectory (versus $\mathcal{O}(D^4)$ for explicitly storing a dense superoperator propagator $\exp(\mathsf{L}\Delta t)$), with total ensemble cost scaling as $\mathcal{O}(N_T D)$ when $N_T \ll D$ \cite{Wiseman_Milburn_2009}. Combined with the symmetry-sector contraction and matrix-free GPU propagation described in the compuational details section, this substantially lowers both memory usage and runtime.

\subsection{Effective Dissipative Mean-field Hamiltonian and the Master Equation}
Starting with the Hamiltonian \ref{eq:bh-loss-hamiltonian} and the Master equation \ref{eq:bh-loss-Master}, it is possible to construct an effective self-consistent non-linear single site mean field theory that approximates qualitatively the behavior of the system due to the collectiveness of the dissipation. Following the usual treatment via the Gutzwiller approximation and the decoupling approximation for the kinetic energy and assuming an homogenous system \cite{Lewenstein}, we have for the effective Hamiltonian,
\begin{equation}
\mathcal{H}_{\textrm{MF}}(\phi)=-2J(\phi\hat{b}^\dagger+\phi^*\hat{b}-|\phi|^2)+\frac{U}{2}\hat{n}(\hat{n}-1)-\mu\hat{n},
\label{MFT:hamiltonian}
\end{equation}
with, $\phi\equiv\phi(t)=\langle\hat{b}\rangle_t$, where have suppressed the site index and the SF order parameter is defined as $\phi\in\mathbb{C}$. The factor of 2 in the tunneling amplitude originates in the 1D geometry we are considering, i.e. the coordination number.
Next, the effective Master equation is formulated as,
\begin{equation}
\frac{d\hat\rho(t)}{dt}
= \mathcal{L}_{\textrm{MF}}[\hat\rho(t)]
= -\frac{\mathrm{i}}{\hbar}[\mathcal{H}_{\textrm{MF}}(\phi(t)),\hat\rho(t)]
  + \frac{\Gamma_{\textrm{PA}}}{4}
    \left[
      2\hat b\hat b\hat\rho(t)\hat b^{\dagger}\hat b^{\dagger}
      -\left\{\hat{n}(\hat{n}-1),\hat\rho(t)\right\}
    \right],
\label{MFT:Master}
\end{equation}
with the time dependent condition $\phi(t)=\langle\hat{b}\rangle_t$. To implement this non-linear Master equation, we work in discrete time. We construct the vectorized form of the propagator and evolve iteratively as follows,
\begin{equation}
\boldsymbol{\rho}_m=
\exp\left(\mathsf{L}_{\textrm{MF}}(\phi_{m-1})\Delta t\right)
\boldsymbol{\rho}_{m-1}, \quad \textrm{with}\quad\phi_m=\mathrm{Tr}(\hat\rho_m\hat b).
\end{equation}
 The time dependent observables will in this case: 
 \begin{eqnarray}
 n(m\Delta t)&=&\mathrm{Tr}(\hat\rho_m\hat n),
 \\
 \Delta^2(m\Delta t)&=&\mathrm{Tr}(\hat\rho_m\hat n^2)- n(m\Delta t)^2,
 \\
 f_c=(m\Delta t)&=&|\phi_m|^2,
 \end{eqnarray}
 with the time averaged quantities as defined previously in \ref{finavg}. The time dependent update of $\phi$ is typical in non-linear equations, as in the Time Split-Step algorithm\cite{Brahyam,BAO2}, but simpler in this case. The approximation scheme is computationally cheap as it requires the construction of a very small Hilbert space, just one site. Therefore, $\dim(\mathcal{F}_{\textrm{MF}})=1+n_{\textrm{max}}$. Note that the non-linear update is strictly necessary to have reasonable results, as a static order parameter fails to capture the role of the quantum fluctuations dynamically generated.

 The consequences of these series of approximations, can be already envisioned from their scheme construction. It is well known \cite{Lewenstein}, that the critical point will be underestimated and it will a second order quantum phase transition \cite{Sachdev} instead of a Berezinskii-Kosterlitz-Thouless transition (BKT) in the 1D system in the absence of dissipation (in the ground state) at integer filling, i.e. a continuous infinite order quantum phase transition. Comparing with the Dissipative Mean-field theory ($\Gamma_{
 \mathrm{PA}}\neq 0$), the results of either the direct solution or the quantum trajectories simulations, we expect this smoothness and shift of the critical behavior to persist quantitatively as $\Gamma_{\mathrm{PA}}>0$. However, a sound qualitative behavior will be expected, and that is what our computations will show.     

\subsection{Computational implementation considerations}

Let $D = \dim(\mathcal{F}) = (1 + n_{\mathrm{max}})^{N_s}$ be the truncated Fock-space dimension~\eqref{eq:bh-loss-fock} and $N_0$ the initial particle number ($N_0 = N_s$ at unit filling). Both the direct Liouvillian solver~\eqref{eq:bh-loss-vectorized} and the site-resolved MCWF trajectories~\eqref{NH-evo} rely on matrix-free Horner-factored third-order Runge--Kutta (RK3) propagation and particle-number sector reduction; the GPU-specific implementation is summarized separately at the end.

\subsubsection{Matrix-free Horner-factored RK3 propagation}

On a uniform grid $m \in \{0, \ldots, M\}$ with step $\Delta t$ and $M = \lfloor t_{\mathrm{max}}/\Delta t \rfloor$, both solvers advance a linear step $\mathbf{v}_{\mathrm{out}} = \exp(\mathsf{G})\,\mathbf{v}_{\mathrm{in}}$, where $\mathsf{G} = \mathsf{L}\Delta t$ for $\boldsymbol{\rho}_{m-1} \to \boldsymbol{\rho}_m$ in the direct solver and $\mathsf{G} = \hat{A}_{\mathrm{NH}} \equiv -\mathrm{i}\Delta t\,\mathcal{H}_{\mathrm{NH}}$ for $|\psi_m\rangle \to |\tilde{\psi}_{m+1}\rangle$ in each trajectory. To obtain third order local accuracy $\mathcal{O}(\Delta t^4)$ (global $\mathcal{O}(\Delta t^3)$) without assembling operator matrices or Krylov bases, we evaluate the propagator in nested Horner form:
\begin{equation}
\hat{U}_{\mathrm{RK3}}(\Delta t)
= I + \mathsf{G}\!\left(I + \frac{1}{2}\mathsf{G}\!\left(I + \frac{1}{3}\mathsf{G}\right)\right).
\end{equation}
with $I$ the appropriate identity matrix depending on the dimension of $\mathsf{G}$.
Computing this inside out needs only one scratch vector alongside the input and output buffers and leaves $\mathbf{v}_{\mathrm{in}}$ intact throughout the step, so $|\psi_m\rangle$ can be reused directly if a jump occurs. In terms of the hopping operator $\hat{K} = \sum_{\langle j,k\rangle}(\hat{b}_j^\dagger \hat{b}_k + \hat{b}_k^\dagger \hat{b}_j)$ and diagonal number operators, $\hat{A}_{\mathrm{NH}}$ is built from precomputed scalar coefficients,
\begin{equation}
\hat{A}_{\mathrm{NH}}
= \frac{\mathrm{i}J\Delta t}{\hbar}\,\hat{K}
- \Delta t\!\left(\frac{\mathrm{i}U}{2\hbar} + \frac{\Gamma_{\mathrm{PA}}}{4}\right)\sum_{j=1}^{N_s}\hat{n}_j(\hat{n}_j - 1)
+ \frac{\mathrm{i}\mu\Delta t}{\hbar}\sum_{j=1}^{N_s}\hat{n}_j,
\end{equation}
and directly enters the matrix-free action of the vectorized Liouvillian~\eqref{eq:bh-loss-vectorized} as
\begin{equation}
\mathsf{L}\Delta t
= I_D \otimes \hat{A}_{\mathrm{NH}}
+ \hat{A}_{\mathrm{NH}}^* \otimes I_D
+ \frac{\Gamma_{\mathrm{PA}}\Delta t}{2}\sum_{j=1}^{N_s} \hat{A}_j^* \otimes \hat{A}_j.
\end{equation}
In the final RK3 stage of a trajectory, the squared norm $\mathcal{N}_{m+1} = \langle\tilde{\psi}_{m+1}|\tilde{\psi}_{m+1}\rangle$ is accumulated simultaneously to evaluate the jump probability $\delta p = 1 - \mathcal{N}_{m+1}$.

\subsubsection{Particle-number sector reduction and local jump selection}

Because $[\mathcal{H}_{\mathrm{NH}}, \hat{N}] = 0$ and each jump operator $\hat{A}_j = \hat{b}_j^2$ lowers the total particle number by two, the Fock space decomposes into fixed-number sectors $\mathcal{F} = \bigoplus_{N=0}^{N_s n_{\mathrm{max}}}\mathcal{F}_N$ of dimensions $D_N$ ($\sum_N D_N = D$).
\begin{itemize}
    \item \emph{Direct Liouvillian solver:} Dynamics stay block-diagonal over $\bigoplus_{q=0}^{\lfloor N_0/2\rfloor}(\mathcal{F}_{N_0-2q}\otimes\mathcal{F}_{N_0-2q})$ in Eq.~\eqref{sectors}. Using Hermiticity to store only upper-triangular entries ($\alpha \le \beta$) in each block reduces the state length from $D^2$ to $\sum_{q=0}^{\lfloor N_0/2\rfloor} D_{N_0-2q}(D_{N_0-2q}+1)/2$.
    \item \emph{MCWF trajectories:} Each trajectory occupies only a single active sector $\mathcal{F}_{N_m}$ of size $D_{N_m}$ at a time, moving monotonically down the parity ladder $N_0 \to N_0 - 2 \to \cdots \to N_0 \bmod 2$ upon jumps.
\end{itemize}
Whenever a jump triggers ($r_1 < \delta p$, $N_m \ge 2$), constructing all $N_s$ candidate post-jump states is avoided via a two-step procedure on the intact pre-step state $|\psi_m\rangle \in \mathcal{F}_{N_m}$: (i) evaluate the diagonal local pair weights $w_j = \langle\psi_m|\hat{n}_j(\hat{n}_j - 1)|\psi_m\rangle$ and their sum $W = \sum_{j=1}^{N_s} w_j$, and sample a single site $j^*$ with probability $P(j \mid \mathrm{jump}) = w_j/W$ from Eq.~\eqref{eq:cond-jump-prob} (independent of $\Gamma_{\mathrm{PA}}$ and $\Delta t$); (ii) apply only $\hat{A}_{j^*} = \hat{b}_{j^*}^2$ to gather amplitudes directly from $\mathcal{F}_{N_m}$ into $\mathcal{F}_{N_m - 2}$, normalizing in the same pass by $1/\sqrt{w_{j^*}}$ since $\|\hat{A}_{j^*}|\psi_m\rangle\|^2 = w_{j^*}$ identically under $n_j \le n_{\mathrm{max}}$.

\subsubsection{Terminal shortcuts and observable averaging}

At the bottom of the parity ladder, trajectories in the single-particle sector $N = 1$ ($D_1 = N_s$) experience zero two-body loss ($w_j = 0$, $\delta p = 0$), so random draws and jumps are disabled and evolution proceeds unitarily; trajectories reaching the vacuum $N = 0$ ($D_0 = 1$) freeze with zero contribution to all observables.

At scheduled measurement steps, linear single trajectory quantities: $n_k = N_m/N_s$, $s^{(2)}_k = \frac{1}{N_s}\sum_{j=1}^{N_s}\langle\psi_m|\hat{n}_j^2|\psi_m\rangle$, and the upper triangle ($i \le j$) of $\rho^{(1)}_{k;\,i,j} = \langle\psi_m|\hat{b}_i^\dagger \hat{b}_j|\psi_m\rangle$ are evaluated strictly within $\mathcal{F}_{N_m}$ and averaged over all $N_T$ trajectories first. The nonlinear observables are then formed from those ensemble averages as
\begin{equation}
\Delta^2(m\Delta t) \approx \left(\frac{1}{N_T}\sum_{k=1}^{N_T} s^{(2)}_k(m\Delta t)\right) - \big[n(m\Delta t)\big]^2,
\qquad
f_c(m\Delta t) \approx \frac{\lambda_{\mathrm{max}}\!\left[\rho^{(1)}(m\Delta t)\right]}{N_s},
\end{equation}
followed by time averaging over the $M+1$ grid points.

\subsection{Hardware-specific CUDA and multi-GPU implementation}

For large parameter sweeps over $(J/U, \Gamma_{\mathrm{PA}}/U)$ and larger lattices $N_s$, the algorithms above are implemented as a matrix-free CUDA/OpenMP solver with the following hardware-dependent optimizations:
\begin{itemize}
    \item \emph{Multi-GPU scheduling and compact indexing:} Parameter points are dynamically scheduled across GPUs via OpenMP, deduplicating shared initial ground states $|\psi_0\rangle$. Basis states are partitioned once into contiguous sectors, allocating each trajectory only a buffer of size $D_{\mathrm{cap}} = \max_q D_{N_0-2q} \ll D$, while decoding occupations on the fly and retrieving bosonic square-root factors from constant-memory lookup tables.
    \item \emph{Mixed precision:} State amplitudes are stored in single precision (FP32) for bandwidth and cache efficiency, while norms $\mathcal{N}_{m+1}$, site weights $w_j$, and cross-trajectory observable reductions are accumulated in double precision (FP64) to avoid cancellation when $\delta p$ is small. Independent per-trajectory \texttt{cuRAND} generators supply jump variates.
    \item \emph{Two tier execution and verification:} Small sectors ($D_{\mathrm{cap}} \le 4096$) pack multiple trajectories per thread block in a persistent shared-memory kernel with early exit when all trajectories reach $N = 0$. Larger sectors ($D_{\mathrm{cap}} > 4096$) use L2-batched sub-batches wrapped in a CUDA Graph covering RK3 propagation, jump decision, and the two-pass local-jump update without per-step host--device synchronization. The leading eigenvalue of $\rho^{(1)}(t)$ is extracted on the host via a Hermitian Jacobi eigensolver, and matrix-free operators, jump weights, and observables are checked against sparse reference matrices at startup for moderate sizes.
\end{itemize}

\begin{table*}[t]
\centering
\caption{Benchmark summary on $2\times$ NVIDIA RTX 6000 Ada GPUs ($dt = 0.0025$, FP32, PBC). Direct Liouvillian runs sweep $N_{\mathrm{cfg}}=4096$ configurations; MCWF runs sweep $N_{\mathrm{cfg}}=128$ configurations (or $4096$ where marked $^*$) with $N_{\mathrm{tr}}=128$ trajectories each.}
\label{tab:benchmarks}
\small
\setlength{\tabcolsep}{4pt}
\begin{tabular}{lccccccrr}
\toprule
Solver & $N_s$ & $N_a$ & $H_{\mathrm{dim}}$ & $L_{\mathrm{tri}}/L_{\mathrm{red}}$$^\ddagger$ & $t_{\max}$ & Mem / Path$^\S$ & Runtime & Time/Cfg \\
\midrule
Liouvillian      & 6  & 4 & $5^6$    & 1,230.8$\times$ & 2.5  & 75.67 MB   & 97.09 s                        & 0.024 s \\
Liouvillian      & 7  & 4 & $5^7$    & 2,415.7$\times$ & 2.5  & 57.83 MB   & 1,448.44 s                     & 0.354 s \\
Liouvillian      & 7  & 4 & $5^7$    & 2,415.7$\times$ & 10.0 & 57.83 MB   & 5,788.53 s                     & 1.413 s \\
Liouvillian      & 8  & 4 & $5^8$    & 4,648.9$\times$ & 2.5  & 250.42 MB  & $\approx$26,050.56 s$^\dagger$ & 6.360 s$^\dagger$ \\
\midrule
MCWF             & 7  & 3 & $4^7$    & 14.5$\times$    & 2.5  & (A) Smem    & 1.35 s     & 0.011 s \\
MCWF             & 8  & 3 & $4^8$    & 17.1$\times$    & 2.5  & (A) Smem    & 3.28 s     & 0.026 s \\
MCWF             & 9  & 3 & $4^9$    & 20.1$\times$    & 2.5  & (B 6.4 MB)  & 36.89 s    & 0.288 s \\
MCWF             & 10 & 3 & $4^{10}$ & 23.4$\times$    & 2.5  & (B 21.9 MB) & 125.58 s   & 0.981 s \\
MCWF             & 11 & 3 & $4^{11}$ & 27.1$\times$    & 2.5  & (B 75.4 MB) & 500.61 s   & 3.911 s \\
MCWF             & 12 & 3 & $4^{12}$ & 31.4$\times$    & 2.5  & (B 65.3 MB) & 1,824.77 s & 14.256 s \\
MCWF             & 13 & 3 & $4^{13}$ & 36.1$\times$    & 2.5  & (B 56.7 MB) & 6,622.15 s & 51.736 s \\
MCWF$^*$         & 6  & 4 & $5^6$    & 36.7$\times$    & 2.5  & (A) Smem    & 24.01 s    & 0.006 s \\
MCWF$^*$         & 7  & 4 & $5^7$    & 51.4$\times$    & 2.5  & (A) Smem    & 50.38 s    & 0.012 s \\
MCWF$^*$         & 7  & 4 & $5^7$    & 51.4$\times$    & 10.0 & (A) Smem    & 173.23 s   & 0.042 s \\
MCWF$^*$         & 8  & 4 & $5^8$    & 71.3$\times$    & 2.5  & (B 2.7 MB)  & 611.14 s   & 0.149 s \\
\bottomrule
\end{tabular}

\vspace{4pt}
\begin{minipage}{\linewidth}
\footnotesize\raggedright
$^\ddagger$For MCWF rows, this column reports the state vector sector reduction $H_{\mathrm{dim}}/D_{N_0}$.\\
$^\S$Active RK3 working-set VRAM per GPU (in MiB; 2 FP32 complex buffers/stage, excluding static lookup tables, $\psi_0$, and accumulators). (A)~Smem evolves in on chip shared memory; (B) denotes the L2-batched global-memory path (total allocated VRAM $\approx$389~MB at $N_s=12$).\\
$^\dagger$Estimated from 159.0 s elapsed for 25/4,096 configurations.\\
$^*$Sweeps $N_{\mathrm{cfg}}=4096$ configurations ($N_{\mathrm{init}}=64$, local $A_i=b_i^2$ loss) with $N_{\mathrm{tr}}=128$ trajectories each.
\end{minipage}
\vspace{4pt}
\end{table*}


\section{Results}
\label{sec:results}

\subsection{Computational benchmarks}

We checked the consistency of direct Lindblad propagation for a five-site
ring by comparing the adaptive Dormand-Prince Runge-Kutta 5(4) CPU
solver with the GPU implementation labelled \texttt{Liouvillian} in
Table~\ref{tab:benchmarks}. The results were consistent, providing an
independent check of the GPU density-matrix propagation.

For larger lattices, the benchmarks in Table~\ref{tab:benchmarks} show
that quantum trajectories substantially reduce the runtime relative to
direct GPU density-matrix propagation. For the comparable six- and
seven-site sweeps with $n_{\mathrm{max}}=4$ and $4096$ parameter
configurations, the measured ratios of direct to trajectory runtimes
range from approximately $4.0$ to $33.4$, including $128$ trajectories
per configuration. Trajectory calculations also extend to thirteen
sites at $n_{\mathrm{max}}=3$, demonstrating the capacity to simulate
larger lattices. These timings establish a computational advantage at
the reported numerical settings; comparisons at equal observable
accuracy require convergence checks.

The trajectory representation also reduces the state-storage cost per
trajectory. For the eight-site calculations with $n_{\mathrm{max}}=4$,
the reported active RK3 working-set memory per GPU is
$250.42\,\mathrm{MiB}$ for direct propagation and
$2.7\,\mathrm{MiB}$ for MCWF. These values describe propagation buffers
under the reported batching strategies; total GPU memory usage also
includes initial states, lookup tables, observable accumulators, and
other allocations.

\subsection{Particle loss, number fluctuations, and condensate fraction}
\label{sec:physical-results}

\begin{figure}
        \centering
        \includegraphics[width=0.7\linewidth]{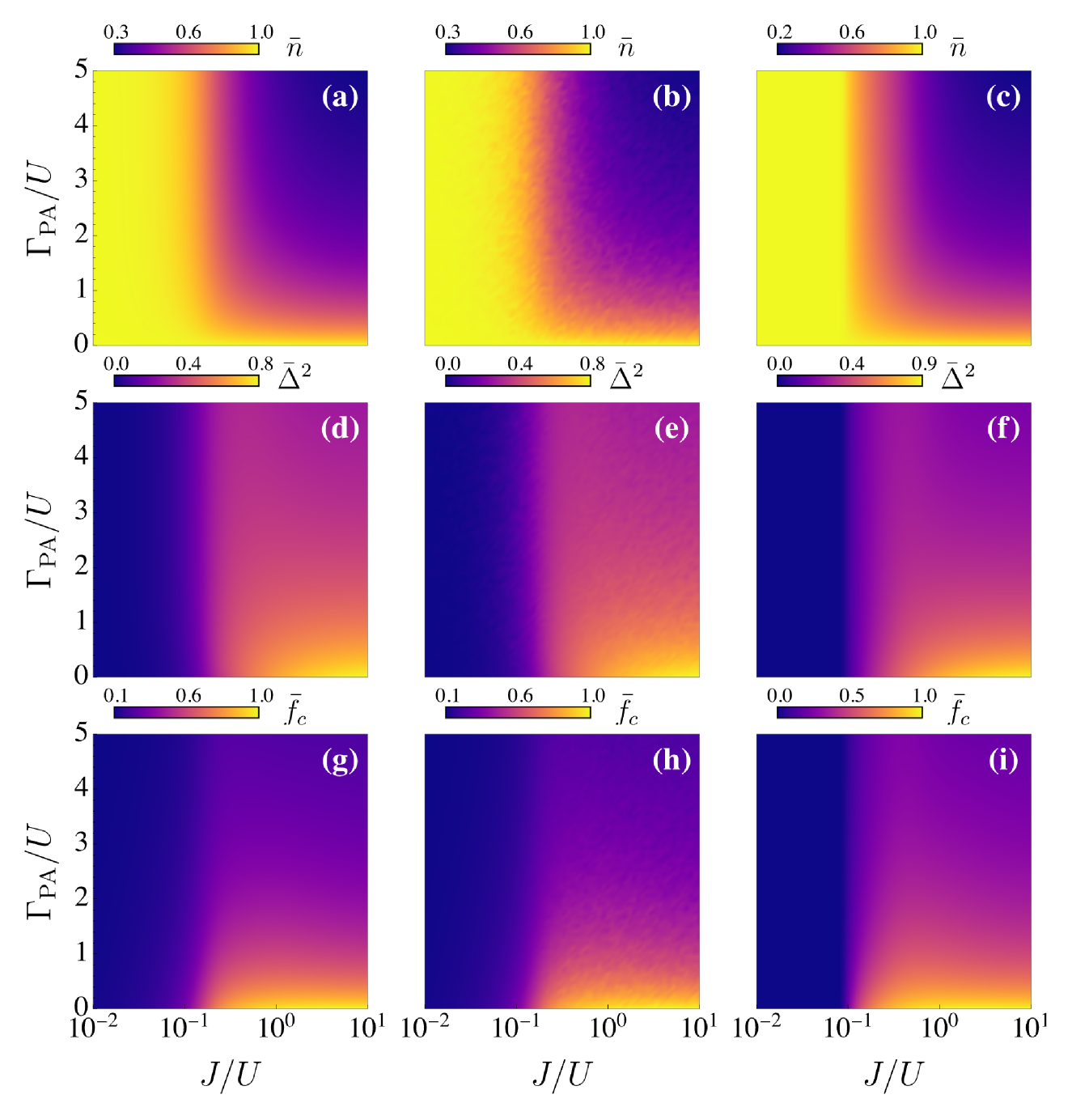}
        \caption{
        {\bf{Time averaged observables for the number ($\bar n$), number fluctuations ($\bar \Delta^2$) and condensate fraction ($\bar f_c$) for $t_{\max}=2.5/U$.}} Panels (a), (d), (g): Liouvillian solution. Panels (b), (e), (h): Quantum trajectories simulation with 128 trajectories. Panels (c), (f), (i): Effective single site nonlinear mean-field theory. Parameters are: $\Delta t=0.0025/U$, $n_{\max{}}=4$. 
        }
        \label{fig:PD_2.5}
    \end{figure}

\begin{figure}
        \centering
        \includegraphics[width=0.7\linewidth]{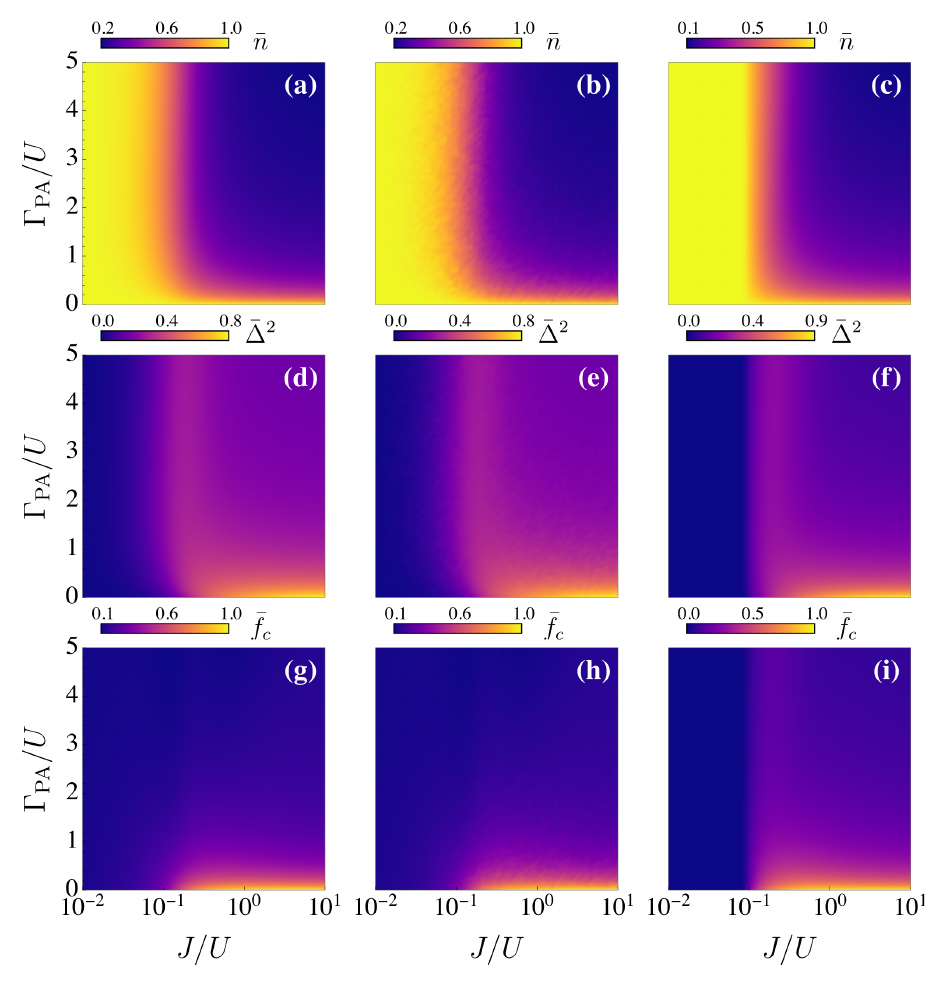}
         \caption{
         {\bf{Time averaged observables for the number ($\bar n$), number fluctuations ($\bar \Delta^2$) and condensate fraction ($\bar f_c$) for $t_{\max}=10.0/U$.}} Panels (a), (d), (g): Liuovillian solution. Panels (b), (e), (h): Quantum trajectories simulation with 128 trajectories. Panels (c), (f), (i): Effective single site nonlinear mean-field theory.
         Parameters are: $\Delta t=0.0025/U$, $n_{\max{}}=4$.
        }
        \label{fig:PD_10}
    \end{figure}

In figures \ref{fig:PD_2.5} and\ref{fig:PD_2.5} we show
the time averages of the mean occupation $\bar n$, number fluctuations
$\bar\Delta^2$, and
condensate fraction $\bar f_c$ as functions of $J/U$ at short final times $t_{\max{}}=2.5/U$ and long final times $t_{\max{}}=10/U$, for several photoassociation loss rates
$\Gamma_{\mathrm{PA}}$ and tunneling values. 

For the small lattice sizes accessible to both
solvers, direct Liouvillian propagation and quantum trajectories show
very good quantitative agreement for all three observables. This
comparison supports the numerical consistency of the trajectory
implementation for the observables and parameter range tested. The discrepancy between the mean-field prediction for $f_c$ and the
direct Liouvillian and quantum-trajectory results grows as
$\Gamma_{\mathrm{PA}}$ increases and becomes more pronounced at longer
 final times for the averages. These trends indicate reduced quantitative accuracy
of the single site Gutzwiller approximation for the condensate occupation
at stronger loss rates and longer observation times within the
parameter and time ranges studied, see Table \ref{tab:errors}. In our simulations, paradoxically, we find that the mean-field theory overestimates the effect of quantum fluctuations and the condensate fraction. The origin of this is the collective form of the dissipator, coupling with the same $\Gamma_{\mathrm{PA}}$ all the atoms. This is surprising in the light of the ground state behavior in 1D\cite{LewensteinED,Burnett2} for small $N_s$, where quantum fluctuations are enhanced and mean-field theory should under estimate fluctuations. As one approaches the $N_s\gg 1$ limit and the BKT transition behavior\cite{McCulloch,Stephen}, this 1D effect should be more visible at criticality. 

\begin{table}[t]
\centering
\caption{Absolute error comparison for Quantum trajectories simulations (MCWF) and the mean field calculations (MF) with respecto to the Liouvillian solution across the whole phase diagram for $t_{\max} = 2.5/U$ (fig.\ref{fig:PD_2.5}), $t_{\max} = 10/U$ (fig.\ref{fig:PD_10}) and $n_{\max{}}=4$.}
\label{tab:errors}
\small
\setlength{\tabcolsep}{6pt}
\begin{tabular}{lrrrr}
\toprule
 & MCWF(2.5) & MF(2.5) & MCWF(10) & MF(10) \\
\midrule
$\mathrm{err}(\bar{n})$        & 0.0417012 & 0.0649054 & 0.0469618 & 0.191108 \\
$\mathrm{err}(\bar{\Delta}^2)$ & 0.0305191 & 0.0984095 & 0.0305434 & 0.168539 \\
$\mathrm{err}(\bar{f}_c)$      & 0.0374569 & 0.28471   & 0.0442358 & 0.28471  \\
\bottomrule
\end{tabular}
\end{table}

At weak hopping, the occupation remains close to unit filling and
number fluctuations are small, indicating strongly suppressed pair
losses. Increasing $J/U$ leads to greater depletion and larger number
fluctuations, with the curves developing loss rate dependent plateaus
over the larger hopping region shown in both Figs. \ref{fig:PD_2.5} and Fig. \ref{fig:PD_10}. For large $t_{max{}}$, the regions with protection from losses shrink ad it would be expected as the accumulation of the signal due to atom dynamics increases and delocalization regions grow over time.

\begin{figure}
        \centering
        \includegraphics[width=0.95\linewidth]{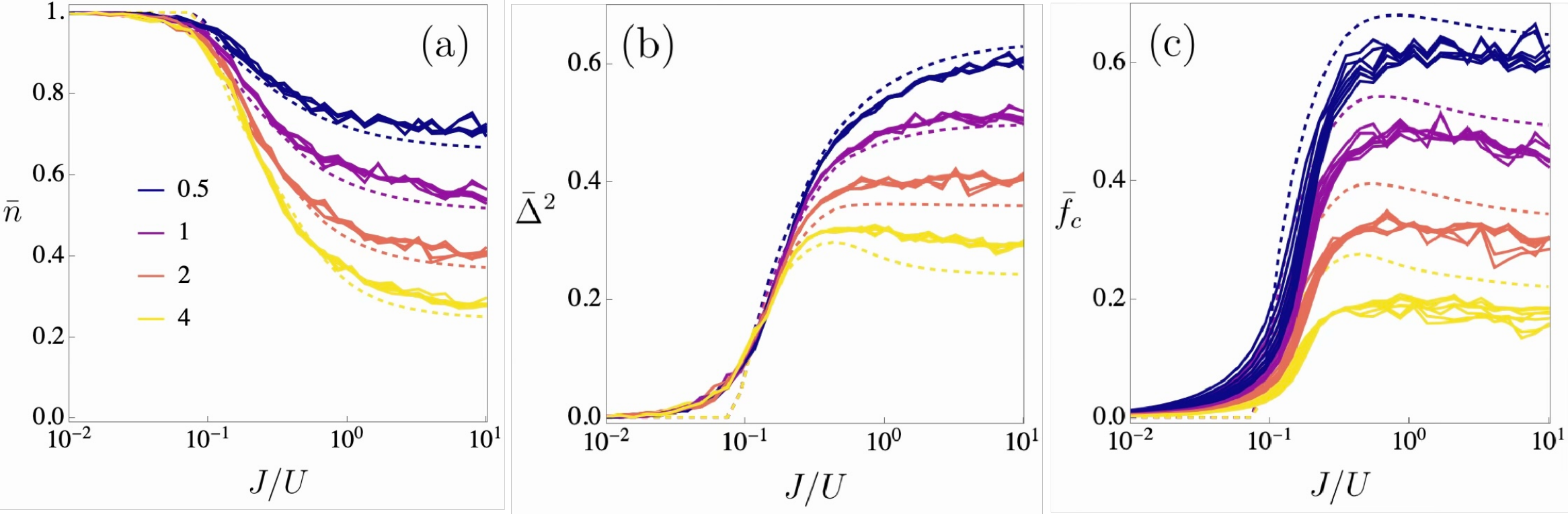}
         \caption{
          {\bf{Time averaged observables for the number ($\bar n$), number fluctuations ($\bar \Delta^2$) and condensate fraction ($\bar f_c$) for $t_{\max{}}=2.5/U$. and different $N_s$}} 
         Results from the effective single site nonlinear mean-field theory are dashes in all plots corresponding to the values of  $\Gamma_{\mathrm{PA}}/U$ in color. Solid lines are simulations from quantum trajectories for $N_s=7,8,9,10,11,12,13$, they are practically indistinguishable. In panel (c) the values of $\bar f_c$, have been shifted and re-scaled as described in the main text. 
         Parameters are: $\Delta t=0.0025/U$,$n_{\max{}}=3$.
         }
        \label{fig:Large_N}
\end{figure}

A notable result is the close overlap of the occupation and fluctuation curves for $N_s=7$ to $13$, as shown in Figs.~\ref{fig:Large_N}(a) and (b). For each fixed loss rate, both quantities
are nearly independent of the number of sites within the resolution
of the plotted data. Thus, the local occupation statistics exhibit
only weak size dependence over the lattice sizes and observation
conditions investigated. Compared with the MF results $\bar n$, $\bar \Delta^2$ and rescaled $\bar f_c$, show good qualitative agreement for finite dissipation for small average times, as expected from Fig. \ref{fig:PD_10}. 

\begin{figure}
        \centering
        \includegraphics[width=0.95\linewidth]{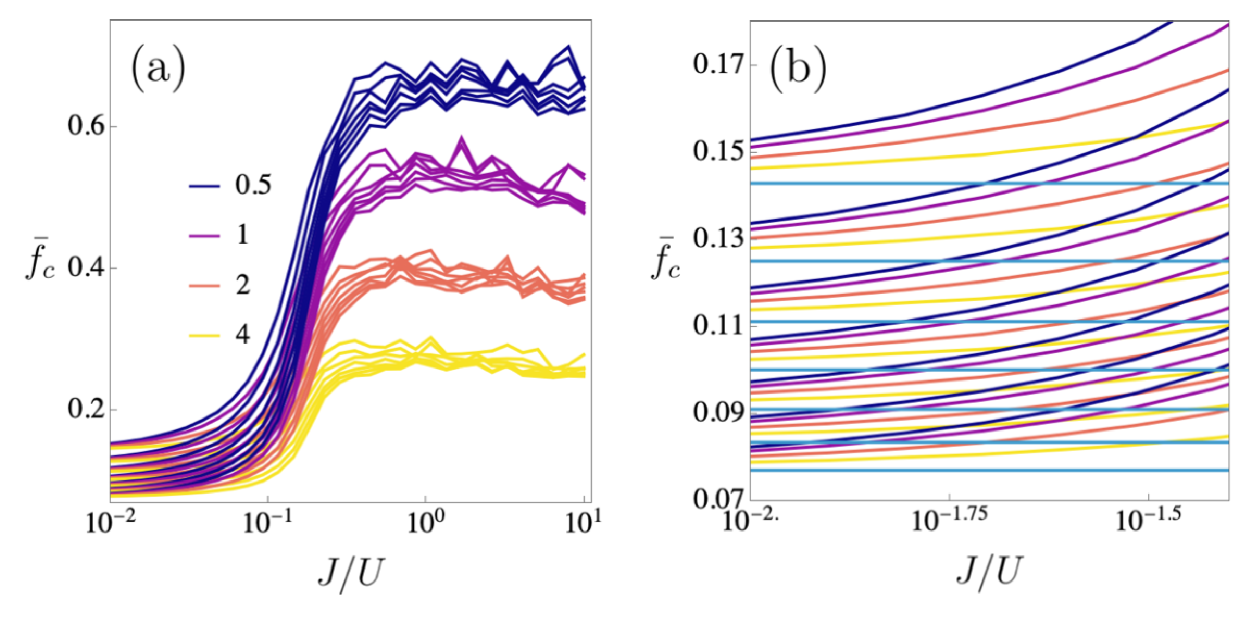}
         \caption{
          {\bf{Time averaged condensate fraction ($\bar f_c$) for $t_{\max{}}=2.5/U$ without rescaling and different $N_s$}}. 
         The values of  $\Gamma_{\mathrm{PA}}/U$ are in color. Solid lines are simulations from quantum trajectories for $N_s=7,8,9,10,11,12,13$.
         Panel (a): Results for quantum trajectories without rescaling. Panel (b): Zoom to the strongly interacting limit, the light blue horizontal lines are the limits for each simulation in the MI, $1/N_s$. Note that different $\Gamma_{\mathrm{PA}}$ values for each $N_s$ value converge to $1/N_s$ as $J/U\to 0$. 
         Parameters are the same as in figure \ref{fig:Large_N} .
         }
        \label{fig:zoom}
\end{figure}

The unscaled $f_c$ curves in Fig.~\ref{fig:zoom}(a) and (b)
exhibit a more visible dependence on lattice size. With the adopted
normalization,
$f_c=\lambda_{\mathrm{max}}[\rho^{(1)}]/N_s$, this observable measures
the occupation of the leading one-body mode per site. In the
unit-filled Mott limit, $\rho^{(1)}$ approaches the identity matrix,
whose eigenvalues are all unity, giving $f_c\to1/N_s$.
Consequently, the curves approach different finite-size baselines
at weak hopping.

To account for this baseline and place the curves on a common
reference scale, we define
\begin{equation}
    \widetilde f_c=
    \frac{f_c-1/N_s}{1-1/N_s}.
    \label{eq:rescaled-condensate}
\end{equation}
This transformation maps $f_c=1/N_s$ to zero and $f_c=1$ to unity.
The rescaled curves in Fig.~\ref{fig:Large_N}(c) collapse
closely onto a common curve for each fixed $\Gamma_{\mathrm{PA}}$.
The different loss rates retain distinct curves. Over the tested
range $N_s=7$ to $13$, the observed collapse can therefore be expressed
empirically as
\begin{equation}
    f_c(J/U,\Gamma_{\mathrm{PA}},N_s)
    \simeq \frac{1}{N_s}
    +\left(1-\frac{1}{N_s}\right)
    F_{\Gamma_{\mathrm{PA}}}(J/U),
    \label{eq:condensate-collapse}
\end{equation}
where $F_{\Gamma_{\mathrm{PA}}}$ denotes the common rescaled curve
at the chosen observation time. The collapse indicates that the
apparent size dependence of the unscaled condensate observable is
largely accounted for by its finite-size baseline and the associated
rescaling. Together with the overlap of $\bar n$ and $\bar \Delta^2$, this
identifies a simple dependence on lattice size for the three
observables under the conditions studied.

\section{Conclusions}
\label{sec:conclusions}

We have formulated a comparative computational framework for
Bose-Hubbard lattices with local two-body losses, combining direct
Lindblad integration, quantum trajectories, and a self-consistent
single-site Gutzwiller approximation. For the smaller lattices accessible
to both solvers, direct Liouvillian propagation and quantum trajectories
show very good quantitative agreement for the mean occupation, number
fluctuations, and condensate fraction. An independent
five-site calculation using adaptive Dormand--Prince Runge--Kutta
integration also gave results consistent with the GPU Liouvillian
solver. These comparisons support the numerical consistency of the
implementations for the observables and conditions tested.

For the averaged over time observables considered, increasing $J/U$ produces
greater depletion and larger number fluctuations. For each loss rate,
the number occupation and number fluctuation curves nearly coincide across
$N_s=7$ to $13$, revealing weak dependence on lattice size over the
range investigated, see Fig.\ref{fig:Large_N}. Particle-number parity additionally imposes an exact constraint on depletion: an odd initial particle number excludes
the vacuum and gives $n(t)\geq1/N_s$. The observed overlap therefore
characterizes the finite-time behavior under the conditions studied.

The averaged over time condensate fraction,
$\bar f_c=\lambda_{\mathrm{max}}[\rho^{(1)}]/N_s$, exhibits a finite-size
baseline $1/N_s$ in the unit-filled Mott limit Fig. \ref{fig:zoom} (a) and (b), consistent with elementary calculations \cite{Caballero4} in the ground state. Subtracting this
baseline and dividing by $1-1/N_s$ produces a close collapse of the
curves for $N_s=7$-$13$ at each fixed loss rate, see Fig.\ref{fig:Large_N} (c). Thus, much of the
apparent size dependence of $\bar f_c$ is accounted for by this offset and
rescaling, while the different loss rates retain distinct curves.

The computational benchmarks demonstrate the practical benefit of the
trajectory representation. For comparable six- and seven-site sweeps
with $n_{\mathrm{max}}=4$, the measured ratios of direct to trajectory
runtimes range from approximately $4.0$ to $33.4$, including $128$
trajectories per configuration. The eight-site comparison also shows
substantially smaller active propagation buffers for the trajectory
implementation under the reported batching strategies. Trajectory
benchmarks extend to thirteen sites at $n_{\mathrm{max}}=3$.

These findings support quantum trajectories as an efficient approach
to correlated dissipative lattices while retaining the many-body
amplitudes within the active particle-number sector. Further calculations
should establish how the observed curve collapse depends on observation
time and test convergence with respect to trajectory number, time step,
and occupation cutoff. Matched comparisons are also needed to quantify
the accuracy of the Gutzwiller approximation.

Our findings point to the existence of regimes with suppressed particle
loss and unwanted occupation fluctuations. Tuning
$\Gamma_{\mathrm{PA}}$, $J$, and $U$ could therefore provide a route to
more stable dissipative atomic systems and help mitigate noise in
quantum computing platforms whose encodings are sensitive to these
processes. Establishing the benefit for quantum information storage and
processing would require evaluating coherence and fidelity for a
specific encoding.

The numerical strategies developed here could also improve the
efficiency of algorithms for other open many-body systems. In
particular, they could complement tools such as \texttt{MulAtoLEG},
which systematically generates atomic master
equations~\cite{kunold2026mulatoleg, kunold2026codebase}.
Atomic phenomena governed by
interatomic interactions and correlations require an explicitly
many-atom description~\cite{kunold2025collective}. Such calculations can
become prohibitive because the Hilbert-space dimension grows
exponentially with atom number. Combining automated equation generation
with matrix-free propagation, quantum trajectories, and symmetry
reductions where applicable could reduce storage and propagation costs
and extend the range of atomic ensembles accessible to numerical
investigation.

\authorcontributions{Conceptualization, S.F.C-B.;
methodology, S.F.C-B. and A.K.B;
software, S.F.C-B. and A.K.B;
validation, S.F.C-B. and A.K.B;
formal analysis, S.F.C-B.;
investigation, S.F.C-B.;
resources, S.F.C-B. and A.K.B;
data curation, S.F.C-B. and A.K.B;
writing---original draft preparation, S.F.C-B. and A.K.B;
writing---review and editing, S.F.C-B. and A.K.B;
visualization, S.F.C-B. and A.K.B.;
supervision, S.F.C-B. and A.K.B.;
project administration, S.F.C-B. and A.K.B.;
funding acquisition, S.F.C-B.
All authors have read and agreed to the published version of the manuscript.}

\funding{This research was funded by
LSCSC-LANMAC supported by DGAPA-UNAM- PAPIIT
grant numbers IG101826 and IN118823;
SECIHTI grant number LNC-2023-51, UNAM-CIC: Apoyo a Laboratorios Nacionales 2025;
CONAHCYT-CB grant number A1-S-30934,
and Departamento de Ciencias Básicas, UAM-A
grant number CB003-25, 22322036. This S.F.C-B. and LSCSC-LANMAC was partially supported by the NVIDIA Academic Grant Program: Simulation
of ultracold atomic systems via optimized methods, and used
NVIDIA RTX 6000 Ada.}

\dataavailability{The numerical datasets underlying the figures and the
scripts used to generate them are provided in the Supplementary Materials
accompanying this article. Further inquiries regarding the data and
scripts may be directed to the corresponding author.}

\acknowledgments{
During the preparation of this study, the authors used ChatGPT (OpenAI) to assist
in adapting, and debugging the C implementation for direct integration
of the Lindblad equation, as well as Python and shell scripts for parameter sweeps,
observable evaluation, and visualization. Moreover, Gemini (Google) was used to further develop the matrix free methods and additional optimizations of the algorithm, aid in the CUDA C++ implementation and formulate additional scripts for Julia and Mathematica for visualization, manipulation of data and initial state preparation based on methods designed and with basic implementations by the authors.
Additional assistance involved
drafting and editing portions of the manuscript, and checking bibliographic information.
The prompts specified the authors’ numerical requirements,
and text to be revised. The authors retain full responsibility for reviewing and
validating all AI-assisted code and text, and for the numerical results,
scientific interpretation, and conclusions of this work.
}

\conflictsofinterest{The authors declare no conflicts of interest.}

\begin{adjustwidth}{-\extralength}{0cm}

\reftitle{References}

\bibliographystyle{unsrtnat}
\bibliography{main}

\PublishersNote{}
\end{adjustwidth}
\end{document}